# Continuous Cosserat Composites with Helical Fibers Rotate Acoustic Waves

**Authors:** Wenbing Wu[1,2,3,4]*[†], Wenting Cheng[2,5,6†], Hongju Jung[1,2,3], Jun Lu[1,2,3], Andrea A. Poli[7], Fan Liu[2,5], Ellen M. Arruda[7], Xiaoming Mao[2,5]*, Nicholas A. Kotov[1,2,3]*

**Affiliations:**

[1]Department of Chemical Engineering, University of Michigan; Ann Arbor, MI 48109, USA

[2]Center For Complex Particle Systems (COMPASS), University of Michigan; Ann Arbor, MI 48109, USA

[3]Biointerfaces Institute, University of Michigan; Ann Arbor, MI 48109, USA

[4]Michigan Center for Materials Characterization, University of Michigan; Ann Arbor, MI 48109, USA

[5]Department of Physics, University of Michigan; Ann Arbor, MI 48109, USA

[6]Department of Physics, Emory University; Atlanta, GA 30322, USA

[7]Department of Mechanical Engineering, University of Michigan; Ann Arbor, MI-48109, USA

*Corresponding author. Email: wenbingw@umich.edu, maox@umich.edu, kotov@umich.edu

[†]These authors contributed equally to this work.

**Abstract:** Circular polarization of sound waves requires coupled transversal and rotational motion enabled by architected lattices. However, their acoustic properties are drastically altered by ambient media. Implementing Cosserat theory, here we demonstrate continuous composites that rotate polarization of acoustic waves due to twisted carbon nanotube inclusions with millimeter scale chirality. These materials reveal transverse-wave polarization rotation exceeding 90° across 2–20 kHz. The direction of polarization rotation is tunable and reversed depending on the fiber helicity, which originates as predicted due to the splitting of left- and right-circularly polarized shear modes. The non-porous composite architecture allows the acoustic rotation to persist nearly unchanged in water, which enables these continuous Cosserat composites to be used for biomimetic propulsion, noise control, and biomedical diagnostics in liquid environments.

# Main

Chiral solids rotate the polarization plane of both light (*1–4*) and sound (*5–9*), converting a linearly polarized transverse wave into a continuously rotating one during propagation. This polarization rotation originates from the different propagation velocities of left- and right-circularly polarized eigenmodes and therefore accumulates with propagation distance. Such rotatory power is well established in optical materials and metamaterials, where structural chirality enables strong control over polarization, circular dichroism, and other spin-dependent interactions (*10–19*). Extending these concepts from electromagnetic to mechanical waves offers opportunities for controlling acoustic polarization and angular momentum, yet experimental realizations of chiral acoustics remain comparatively limited (*20–26*).

Although both electromagnetic waves and transverse elastic waves support circular polarization (*27*, *28*), achieving polarization rotation in elastic media presents distinct challenges (*29*). Unlike optics, where birefringence naturally arises through electromagnetic couplings with molecular or structural chirality, the local kinematics of materials with conventional elasticity is described by translational displacement, without an independent rotational degree of freedom. Consequently, the two circularly polarized transverse elastic modes remain degenerate. The theory of Cosserat or micropolar elasticity (*5,6*) demonstrated that circular birefringence of acoustic wave is possible in when conventional translational deformation is coupled to local micro-rotations (*7,8*). By other words, microscale chirality of the media lifts the degeneracy between left- and right-circularly polarized transverse modes and rotating the polarization of the acoustic wave.

Most experimental demonstrations of such effects have relied on architected mechanical metamaterials composed of periodically arranged chiral unit cells (*20–26*). In these systems, local rotations arise from deformation of the lattice architecture, and acoustical activity has been demonstrated through the resulting coupling between translational and rotational motion. While this approach provides powerful geometric control over mechanical chirality, it encodes the rotational degrees of freedom into discrete load-bearing architectures rather than into a continuous material. An alternative route, envisioned in the pioneering work of Lakes and co-workers (*8*), is to impart Cosserat behavior to a conventional continuum by embedding stiff chiral inclusions with chirality comparable to the wavelength of soundwaves within a softer matrix. Such soft–hard composites provide a conceptually distinct platform in which local rotational motion originates from the embedded chiral microstructures while the surrounding matrix maintains a continuous mechanical medium.

Here, we realize this concept using helically twisted carbon nanotube (CNT) yarns embedded in a polydimethylsiloxane (PDMS) matrix. The large stiffness contrast between the CNT yarns and the elastomeric matrix enables the helical inclusions to couple transverse deformation to local rotational motion, while their handedness and geometry provide direct control over the resulting chiral mechanical response. Using stroboscopic elasto-dynamic imaging with nanometer-scale displacement precision (*20, 30*), we directly observe polarization rotation of transverse mechanical waves across 2–20 kHz, with the direction of rotation reversing with helix handedness and rotation angles exceeding 90°. Finite-element dispersion analysis reveals that the effect originates from the splitting of left- and right-circularly polarized shear modes. The polarization rotation can be systematically tuned through helix pitch, yarn diameter, and propagation length. Importantly, the chiral response persists when the composite is immersed in water, exhibiting nearly identical polarization rotation to that measured in air. These results demonstrate tunable chiral acoustics in a continuum Cosserat composite and establish a pathway toward mechanical polarization control in liquid environments relevant to acoustic manipulation, soft robotics, and biomedical systems.

## Cosserat Composites with Helical Inclusions

Carbon nanotube (CNT) yarns were twisted into left- and right-handed helices (**Figure 1a-d**) and embedded in a polydimethylsiloxane (PDMS) precursor mixture. The mixture was thermally cured, and the resulting composite was subsequently cut into the desired shape and dimensions.

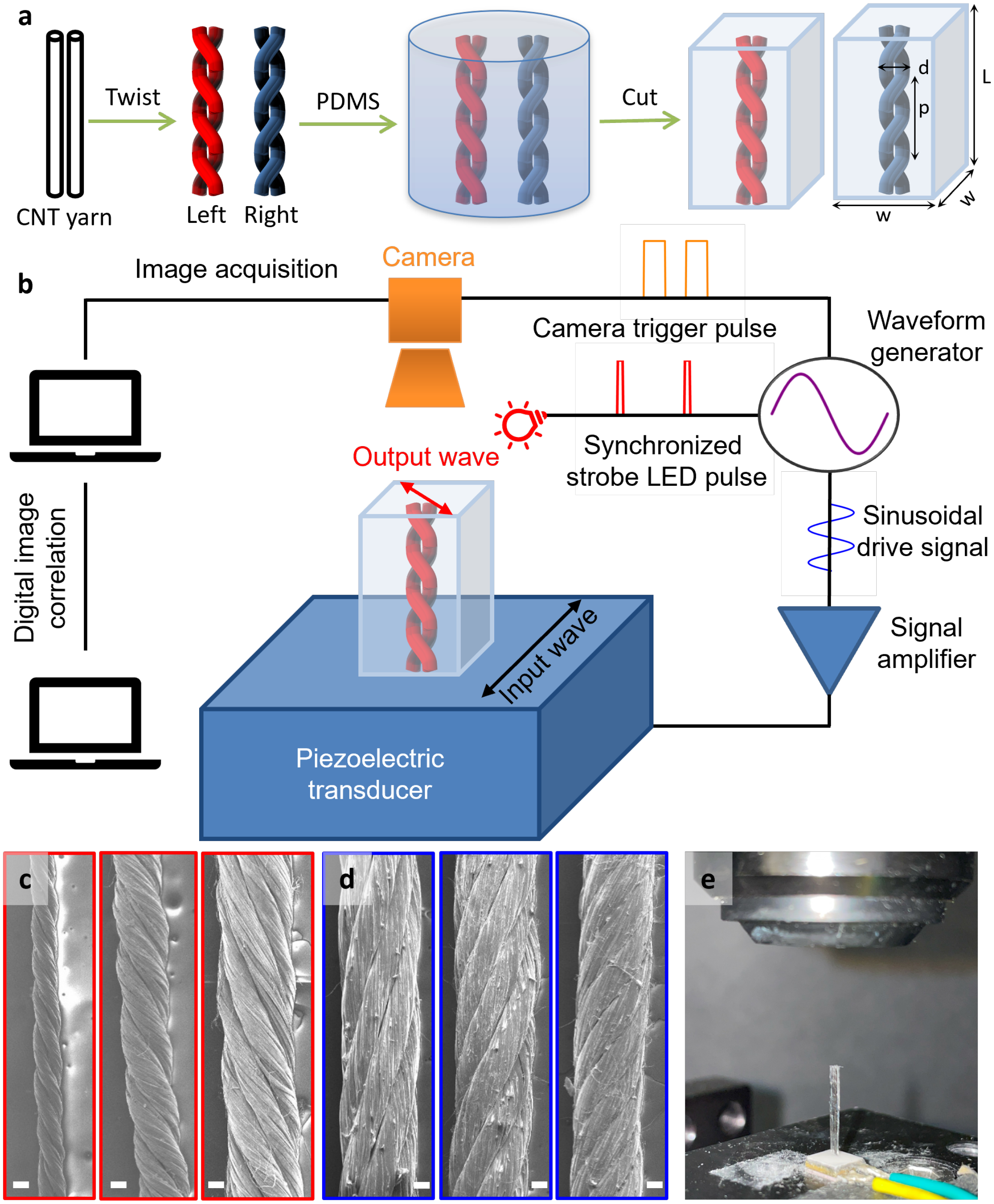

**Figure 1.** (**a**) Schematic illustration of the fabrication process of the chiral mechanical composite. d, p, L and w denote the yarn diameter, helix pitch, sample height and cross-sectional width, respectively. Left-handed samples are outlined in red and right-handed samples in blue. (**b**) Schematic of the spatiotemporal elasto-dynamic imaging system. SEM images of left-handed twisted fibers (**c**) with varying diameter, 150 μm, 300 μm and 500 μm and right-handed twisted fibers (**d**) with varying pitch, 3 mm, 2 mm and 1 mm. Scale bar is 100 μm. (**e**) Photograph of a sample under experiment.

The chiral mechanical effect, manifested as the rotation of the polarization plane of linearly polarized transverse mechanical waves, was measured using a custom-built spatiotemporal elasto-dynamic imaging set-up (**Figure 1b** and **1e**) (*20*). A linearly polarized shear wave of prescribed frequency was generated at the base of the composite pillar via a piezoelectric transducer and propagated through the sample. The polarization directions at both the input (transducer) and output (free) surfaces were measured using a stroboscopic digital imaging setup. In brief, the high-speed surface motion was captured by a low-frame-rate camera (20 Hz) equipped with a 20× optical objective (spatial resolution ~204 nm per pixel, **Figure S1**), under pulsed LED illumination with a short duty cycle (1.5%). The LED pulses were synchronized with the input wave frequency and introduced with a controlled phase delay, $\varphi$. Because both the input and output surfaces undergo planar harmonic motion, the surface returns to the same position at the same phase within each oscillation cycle. By varying $\varphi$, a series of time-resolved surface snapshots was acquired. These images were then cross-correlated with a reference frame ($\varphi = 0$), allowing extraction of displacement fields in both the $x$ and $y$ directions using the digital image correlation technique (*30*). The mechanical wave polarization was reconstructed by plotting the $y$-direction displacement versus the $x$-direction displacement. A representative example of the measurement and analysis process is provided in **Figure S2**. This setup enables displacement measurements with nanometer-scale precision, with a noise level of approximately 2 nm (**Figure S3**).

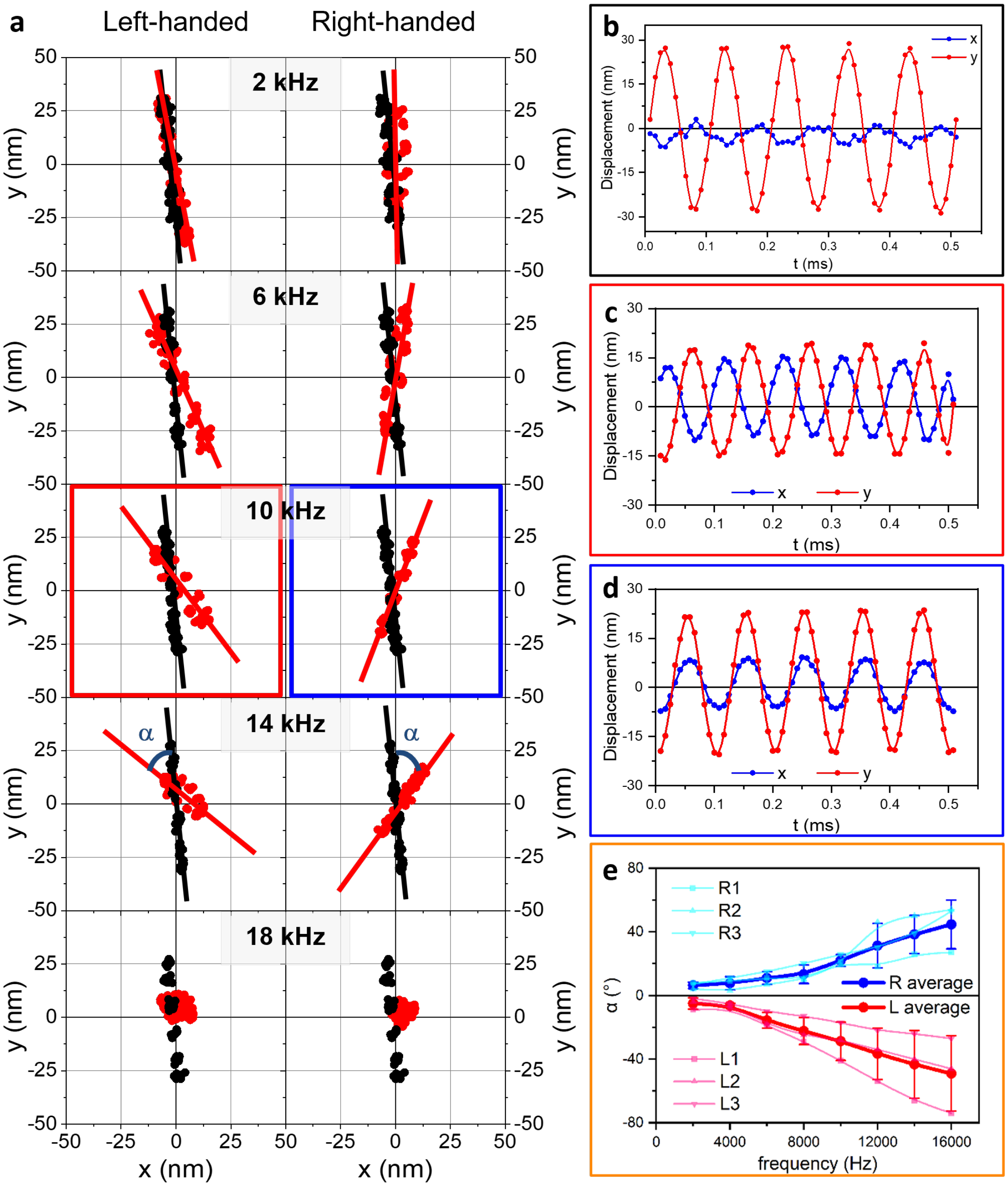

**Figure 2.** (a) Polarization rotation of left- and right-handed composites at various frequencies. Black curves represent the input wave polarization direction, and red curves represent the output wave polarization direction. (b - d) Time-resolved displacements in the x and y directions measured at the piezoelectric transducer (b), and at the free surface of the left-handed (c) and right-handed (d) samples under 10 kHz excitation. (e) Polarization rotation angle as a function of input frequency. Each average (solid curves) was calculated from independent measurements on three different samples (faint curves). R and L denote right- and left-handed samples; subscripts 1–3 denote the three independent samples. The red and blue frames in (a), (c) and (d) mark the left- and right-handed samples, respectively.

A typical sample consisted of a 300 μm-diameter and a helix pitch of 2 mm CNT yarn embedded in a parallelepiped-shaped PDMS pillar with a height of 5 mm and a cross section of 1 mm x 1 mm. Samples of both left- and right-handed configurations were fabricated. The input and output wave polarization directions were measured at 2 kHz intervals over the frequency range of 2 – 20 kHz. The rotation angle, $\alpha$, was defined as the angle between the input and output polarization directions. Control experiments were performed on achiral samples consisting of pure PDMS without embedded CNT yarns, where no measurable polarization rotation was observed across the entire frequency range (**Figure S4**).

We found that left-handed structures induce counterclockwise rotation of the polarization plane, while right-handed structures cause clockwise rotation (**Figure 2a)**. **Figures 2b** - **2e** show the time-resolved displacements in the x and y directions measured on the surface of the piezoelectric transducer (input wave, **Figure 2b**), and at the free surface (output wave) of the left-handed (**Figure 2c**), and right-handed (**Figure 2d**) samples under 10 kHz excitation (middle row in **Figure 2a**), respectively. The observed phase difference between x and y displacements reveals the rotation of polarization, with opposite trends for different handedness. The magnitude of the rotation increases monotonically with frequency (**Figure 2e**). At higher frequencies (>16 kHz), however, the output polarization becomes unstable and deviates from a linear trajectory, indicating the onset of nonlinear effects or structural instability in the composite (last row in **Figure 2a**).

## Computational chiromechanical models

Finite-element simulations confirm that composites with twisted inclusions exhibit distinct chiral mechanical properties. To elucidate this behavior, we computed the dispersion relation of an infinitely long composite pillar (**Figures 3a** and **3b**). A single helical pitch was taken as the unit cell, with Floquet periodic boundary conditions applied to the top and bottom surfaces and traction-free conditions on all lateral surfaces; geometric and material parameters were taken from the experimental samples (**Table S1**). The calculated bands display a clear splitting of the transverse branch into left-handed (LH) and right-handed (RH) modes, together with distinct twist and longitudinal branches. Simulation details are given in Experimental section.

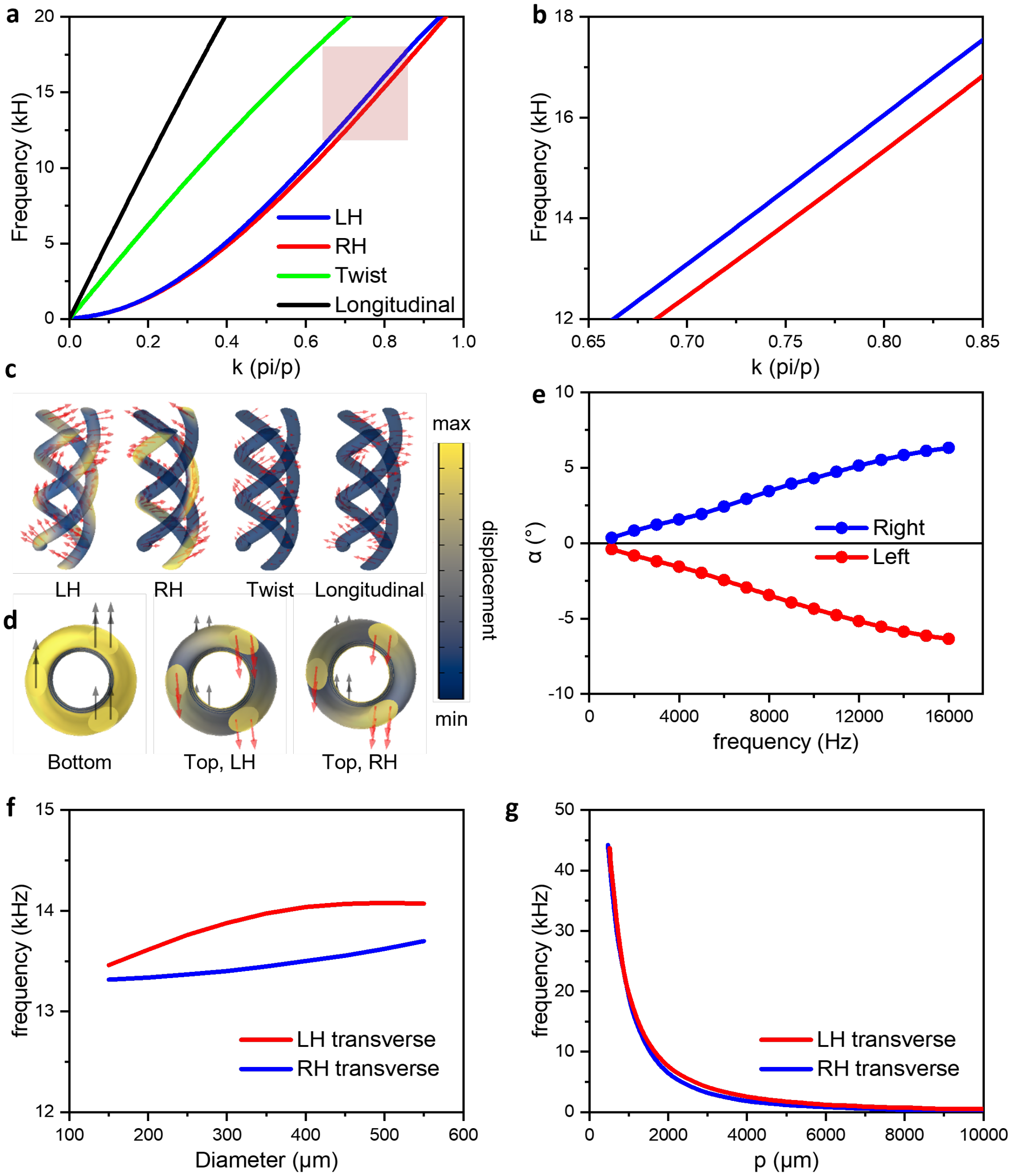

**Figure 3.** (**a**) Dispersion of the left-handed chiral mechanical composite. (**b**) Zoomed-in view of the dispersion in (**a**), showing the clear splitting of the transverse band into right-handed and left-handed bands. The inset depicts the geometry of the chiral mechanical composite with one pitch length; periodic boundary conditions are applied at the top and bottom. (**c**) Mode shape at wave vector $k = 0.5\pi/p$, with the red vectors indicating the displacements. from left to right: LH transverse, RH transverse, twist, and longitudinal modes. (**d**) Displacements (black vectors at the bottom, red vectors at the top) of the finite-length chiral mechanical composite under excitation applied at the bottom surface, showing the occurrence of rotational motion. The color map indicates von Mises stress. (**e**) The rotation angle increases clockwise (counterclockwise) with increasing excitation frequency for the right-handed (left-handed) system. (**f**) Transverse mode splitting at $k = 0.8\pi/\mathrm{p}$ as a function of fiber diameter for fixed pitch length of 1.2 mm. (**g**) Transverse mode splitting at $k = 0.8\pi/\mathrm{p}$ as a function of pitch length for a fixed fiber diameter of 500 μm.

The LH and RH modes of acoustic wave can be expressed as:

$|L\rangle=|x\rangle+i|y\rangle$ (**Equation 1**)

$|R\rangle=|x\rangle-i|y\rangle$ (**Equation 2**)

where $|x\rangle,|y\rangle$ represent the two transverse wave components. A general transverse wave at frequency $\omega$ can be decomposed into these two components

$|\Psi\rangle=A_L |L\rangle \exp(i(k_Lz-\omega t)) + A_R |R\rangle \exp(i(k_Rz-\omega t))$ (**Equation 3**)

A linearly polarized wave along x at height $z=0$ gives $A_L = A_R = A$. Thus the polarization direction at height z follows:

$\Psi_y/\Psi_x=\tan (\Delta k \cdot z/2)$ with $\Delta k=k_L-k_R$ (**Equation 4**)

Thus, the rotation angle is $\alpha = \Delta k \cdot z/2$, which grows linearly with propagation length and verified experimentally in Figure 4j. For the left-handed system, since $\Delta k > 0$, the rotation is counterclockwise.

**Figure 3c** displays the mode shapes of the four modes at a particular wave vector $k = 0.5\pi/p$ ( PDMS region is not shown for clarity). If a fixed frequency was selected, the wave vectors $k$ for the corresponding left- and right-handed waves are different, indicating different wave speeds. Therefore, for a finite-sized composite material with helical inclusions whose pitch is comparable to the wavelength of the acoustic wave, the linear excitation at the bottom surface decompose into the left- and right-handed waves, which have different speeds in this media. Consequently, they arrive at the top surface with a phase difference, which leads to the rotation of the linearly polarized mechanical waves.

This effect can be observed by comparing the input (black) and output (red) waves for right- and left-handed samples **(Figure 3d)**. After propagating through a 5 mm long composite shows the polarization directions the polarization direction of the linear shear wave rotates clockwise by 6.4° for the right-handed sample and counterclockwise by the same amount for the left-handed sample at 16 kHz. The simulated rotation increases monotonically with frequency and reverses sign with handedness (**Figure 3e**), reproducing the experimentally observed trend. More broadly, the simulations capture all qualitative features of the experiments, including the sign reversal with handedness and the increasing rotation with frequency, propagation length, and yarn diameter. Quantitatively, however, the simulated rotation angles are smaller than the measured values. We attribute this discrepancy primarily to the finite-waveguide geometry of the samples. At 20 kHz, the transverse wavelength in PDMS (≈1.4 mm) is comparable to the ~1 mm lateral dimension of the composite, making the chiral response sensitive to the precise cross-sectional geometry and boundary shape. The simulations employ an ideal square prism with a perfectly centered circular helix, whereas the experimental samples inevitably exhibit cross-sectional asymmetry, slight helix eccentricity, and variations in pitch along the propagation direction. To examine the influence of such geometric imperfections, we repeated the calculation using a trapezoidal rather than rectangular cross-section (**Figure S5**). The resulting symmetry breaking substantially enhances the polarization rotation at higher frequencies and produces a steeper frequency dependence, bringing the simulations closer to the experimental observations. The trapezoidal model also exhibits pronounced resonant oscillations below 18 kHz, further illustrating the strong sensitivity of wavelength-scale wave propagation to boundary geometry.

## Tunable Media-Tolerant Acoustic Wave Rotation

To explore the tunability of chiral mechanical rotation, as suggested by the theoretical analysis in **Figure 3**, we systematically varied key geometric parameters of the composite samples, including the helical pitch, CNT yarn diameter, and sample height (**Figure 4**).

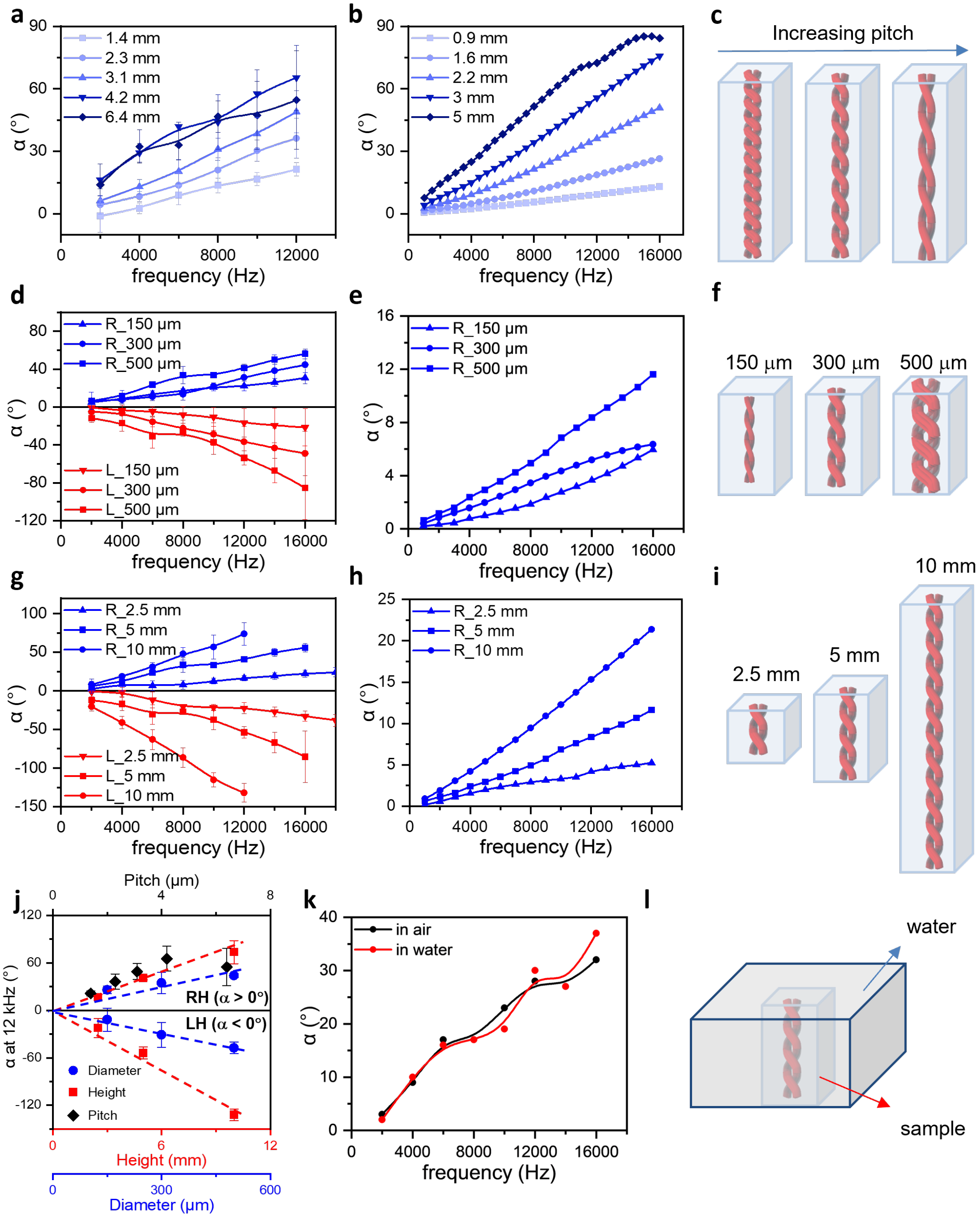

**Figure 4**. Experimental (**a**) and simulated (**b**) rotation angles as a function of frequency for samples with different pitch (**c**). All samples contain RH CNT yarns with a diameter of 500 μm and a height of 10 mm. Experimental (**d**) and simulated (**e**) rotation angles as a function of frequency for samples with different yarn diameters (**f**). All samples have a height of 5 mm and similar pitch length of ~ 2 mm. Experimental (**g**) and simulated (**h**) rotation angles as a function of frequency for samples with different heights (**i**). All samples contain CNT yarns with a diameter of 500 μm, and pitch of ~ 2 mm. (**j**) Rotation angle at 12 kHz as a function of pitch length, sample height, and fiber diameter. Data points above ($\alpha > 0°$) and below ($\alpha < 0°$) the horizontal axis correspond to RH and LH composites, respectively. (**k**) Comparison of experimental rotation angles measured in air and water for a sample with a height of 5 mm, containing a CNT yarn of 500 μm diameter and a pitch of ~3 mm. (**l**) Schematic representation of the experiment in water environment. All experimental data in (**a**), (**d**), and (**g**) are averaged over three independent samples, with error bars denoting the standard deviation.

We first investigated the effect of pitch length by twisting CNT yarns with a fixed diameter of 500 μm into right-handed helices with pitches ranging from 1.4 mm to 6.4 mm. The resulting composites were sectioned into pillar-shaped samples with a height of 10 mm and a square cross-section of 1 mm × 1 mm (**Figure 4c, Figure S6)**. Within this range, the polarization rotation angle initially increases with pitch length, reaches a maximum around 4.2 mm, and then decreases as the pitch is further increased to 6.4 mm (**Figure 4a**). The experimental results in **Figure 4a** show excellent agreement with the open-boundary finite-element simulations in **Figure 4b**, as well as with the periodic-boundary dispersion-based calculations in **Figure 3g**. Furthermore, the calculations in **Figure 3g** predict two limiting behaviors outside the experimentally accessible pitch range. At very small pitch lengths (< 1 mm), a band crossing between the left- and right-handed transverse modes is expected, leading to a reversal in the sign of the rotation angle. Conversely, at very large pitch lengths (> 10 mm), the transverse bands approach degeneracy, resulting in a vanishing rotation angle. These extreme regimes, however, are technically inaccessible in the present experiments due to fabrication constraints and mechanical instability of the composite structures.

We also examined the effect of CNT yarn diameter on the chiral mechanical response. CNT yarns with diameters of 150, 300, and 500 μm were embedded into composite samples with a fixed height of 5 mm and a square cross-section of 1 mm × 1 mm (**Figure 4f**). Both left- and right-handed configurations were investigated. Sample photographs are shown in **Figure S7**. As shown by the experimental measurements (**Figure 4d**) and the corresponding simulations (**Figure 4e**), the polarization rotation angle increases with yarn diameter for both handedness. This dependence is approximately linear as illustrated in **Figure 4j**: the rotation angle measured at 12 kHz scales linearly with the yarn diameter, in agreement with the computed increase of the transverse mode splitting with yarn diameter (**Figure 3f**).

Another important factor, as indicated by the theoretical analysis in **Figure 4h**, is the sample height. To examine this effect experimentally, we fixed the cross-sectional area at 1 mm × 1 mm and varied the sample height from 2.5 mm to 5 mm and 10 mm, using CNT yarns with a diameter of 500 μm (**Figure 4i**). Both experimental measurements (**Figure 4g**) and simulations (**Figure 4h**) show a monotonic increase in the polarization rotation angle with increasing frequency. Notably, for sufficiently tall samples, the polarization rotation exceeds 90° at certain frequencies (**Figure 4g**). At a given excitation frequency, taller samples consistently exhibit larger rotation angles and slightly lower cutoff frequencies, indicating an enhanced chiral response accompanied by an earlier onset of mechanical instability with increasing propagation length. To quantify this dependence, we extracted the rotation angle at 12 kHz for each sample and plotted it as a function of sample height, assigning negative values to left-handed samples and positive values to right-handed ones. As shown in **Figure 4j**, the rotation angle scales linearly with sample height, in good agreement with theoretical predictions.

Beyond geometric tunability, an important consideration for chiral acoustic materials is whether polarization rotation can be maintained when the environment surrounding the Cosserat composite changes, which represents one of the fundamental limitations of architected truss-based metamaterials. This is particularly relevant for applications involving liquids, including acoustic manipulation, soft robotic systems, and biomedical environments. We therefore measured the same chiral composite first in air and subsequently while immersed in water (**Figure 4l** and **Figure S8**). Despite the substantial change in the surrounding medium, the measured polarization rotation remains nearly unchanged over the investigated frequency range (**Figure 4k**). The close agreement between the measurements in air and water demonstrates that the chirality-induced polarization rotation persists in a liquid environment. This environmental robustness distinguishes the observed response from mechanical wave phenomena that depend strongly on coupling to the surrounding medium and highlights the potential of the composite architecture for controlling acoustic polarization in fluidic and biologically relevant environments.

## Conclusion

In summary, we demonstrate chiral acoustics in Cosserat composite continua formed by embedding helically twisted carbon nanotube yarns in a soft PDMS matrix. Using synchronized stroboscopic elasto-dynamic imaging, we directly observe handedness-dependent polarization rotation of transverse mechanical waves across the 2–20 kHz range, with opposite rotation directions for left- and right-handed inclusions and no measurable rotation in achiral controls. Finite-element dispersion analysis attributes this behavior to the splitting of left- and right-circularly polarized shear modes, providing a continuum-mechanical analogue of optical activity in chiral media.

The chiral acoustic response is programmable through the geometry of the embedded helices. By varying pitch, yarn diameter, and propagation length, we show systematic control over the magnitude and sign of polarization rotation. In particular, the approximately linear increase of polarization rotation with propagation length is consistent with the accumulated phase difference between the two circularly polarized shear modes, analogous to rotatory power in optically active media. Importantly, the polarization rotation is preserved upon immersion in water, with nearly identical responses measured in air and water. This persistence in a liquid environment demonstrates that the chiromechanical functionalities of the composite is maintained despite a substantial change in viscoelastic properties of the surrounding environment.

By encoding rotational degrees of freedom through stiff helical inclusions within a soft continuous matrix, this work provides a composite route to realizing Cosserat mechanics without relying on discrete load-bearing lattice architectures. The combination of strong polarization rotation, geometric tunability, and operation in water establishes chiral continuum composites as a platform for controlling mechanical wave polarization, with potential applications in soft robotics mimicking helical motions typical for marine organisms as well as for vibration/noise control, and advanced biomedical diagnostics.

## Experimental

**Preparation of the chiral composites.** Chiral mechanical composites were fabricated by embedding helically twisted CNT yarns into an elastomeric matrix. CNT yarns of different diameters were obtained from DexMat (USA) and manually twisted to produce helices with prescribed handedness and pitch length. The twisted yarns were then fixed within a casting mold. A two-part PDMS precursor (DOW, USA) was prepared by mixing the base and curing agent at a 10:1 weight ratio, followed by degassing under vacuum to remove trapped air bubbles. The PDMS mixture was subsequently poured into the mold containing the pre-aligned helical CNT yarns, ensuring complete infiltration while minimizing disturbance to the helical geometry. The composite was then thermally cured at 70 °C for 4 h. After curing, the solidified composites were demolded and sectioned using a razor blade into pillar-shaped samples with the desired dimensions (typically square cross-sections of ~1 mm × 1 mm and heights ranging from 2.5 to 10 mm).

**Characterization of mechanical wave rotation.** The rotation of mechanical wave polarization was characterized using a custom-built spatiotemporal elasto-dynamic imaging setup. The sectioned composite samples were mounted onto a piezoelectric transducer (Thorlabs, USA) using a thin layer of cyanoacrylate adhesive. A linearly polarized transverse wave was then generated at the base of the sample and propagated along the axial direction. The excitation frequency was varied from 2 to 20 kHz, with measurements performed at 2 kHz intervals. The surface motion at both the input (transducer side) and output (free surface) was captured using a stroboscopic imaging method. Images were recorded with a camera (Teledyne FLIR, USA) operating at a frame rate of 20 Hz, while pulsed LED illumination (Thorlabs, USA) with a duty cycle of 1.5% was synchronized with the excitation signal. Controlled phase delays were introduced between the excitation and LED pulses to sample different points within one oscillation cycle. A total of 12 discrete phase points were acquired over five cycles, yielding a series of phase-resolved images that capture the oscillatory surface motion. The recorded images represent phase-specific snapshots of the surface displacement and were further analyzed using digital image correlation (DIC). Specifically, displacement fields in two orthogonal in-plane directions were extracted for each frame using the Ncorr software[27]. The polarization state of the mechanical wave was reconstructed from the displacement components, and the rotation angle was defined as the angular difference between the input and output polarization directions.

To characterize mechanical wave rotation in an aqueous environment, the composite sample was mounted onto the piezoelectric transducer using the same procedure described above. A small water reservoir was then placed around the sample and filled with deionized water until the composite was fully submerged, while the transducer remained outside the water (**Figures 4l** and **S8**). The polarization rotation was measured using the same stroboscopic imaging setup and DIC analysis procedure as described above. Measurements were performed on the same sample in both air and water to enable direct comparison of the polarization rotation under different surrounding conditions.

**Scanning electron microscopy.** Microscopic images of the twisted yarns were acquired using a Helios Nanolab 650 SEM (ThermoFisher, USA).

**Finite-element simulations.** All simulations were performed in COMSOL Multiphysics using the Solid Mechanics interface. The composite was modeled as a linear elastic PDMS matrix containing a helically twisted, linear elastic inclusion representing the CNT yarn; the helix was generated as a circular cross-section of diameter $d$ swept along a helical path of pitch $p$ with the prescribed handedness. Material parameters are listed in Table S1. Both constituents were treated as isotropic, and the yarn–matrix interface was assumed perfectly bonded, consistent with the full PDMS infiltration observed in the cast samples. Two complementary studies were used. (i) *Dispersion.* A single helical pitch was taken as the unit cell, with Floquet periodic boundary conditions applied to the top and bottom surfaces along the propagation direction $z$ and stress-free conditions on the four lateral surfaces. An Eigenfrequency study was solved while sweeping the Floquet wave number $k$ from 0 to $\pi/p$, yielding the four lowest branches, which were identified as the left-handed (LH) transverse, right-handed (RH) transverse, twist, and longitudinal modes by inspecting their eigenvector fields. The transverse mode splitting was evaluated as $\Delta f = f_{\mathrm{LH}} - f_{\mathrm{RH}}$, and converted to a wave-number splitting through $\Delta k = 2\pi \Delta f / v_{\mathrm{g}}$, where $v_{\mathrm{g}}$ is the group velocity of the transverse branch at the corresponding wave number. (ii) *Finite-length response.* The full pillar geometry (height $L$, square cross-section 1 mm × 1 mm) was modeled with stress-free lateral and top surfaces and a prescribed harmonic in-plane displacement applied uniformly to the bottom surface along $x$, reproducing the experimental transducer excitation. A Frequency Domain study was solved from 1 to 20 kHz in 1 kHz steps. The output polarization direction was obtained by the surface-averaged top-face displacement ($u_x$, $u_y$) over one period, and the rotation angle $\alpha$ was taken as the angle between this direction and the input polarization, using the identical definition as in the experiments. Structural damping was introduced through an isotropic loss factor (Table S1).

The chiral composite was modeled as a PDMS matrix of square cross-section (1 mm × 1 mm) containing a single helical inclusion representing the twisted CNT yarn. Both constituents were treated as homogeneous, isotropic, linear elastic solids; the parameters used are listed in Table S1. The CNT yarn is in reality a twisted, porous, transversely isotropic bundle, but because its axial stiffness exceeds that of PDMS by roughly four orders of magnitude, the computed mode splitting is insensitive to the precise value of the yarn modulus; the isotropic approximation is therefore adequate for the present purpose.

## Acknowledgements:

**Funding:** This work was supported by the Center for Complex Particle Systems (COMPASS) Science and Technology Center (grant NSF 2243104), and the Office of Naval Research (grant MURI N00014-20-1-2479).

**Conflict of Interest:** The authors declare no conflict of interest.

**Table of Contents:**
Helically twisted carbon nanotube yarns embedded in soft elastomeric matrices enable handedness-dependent polarization rotation of transverse mechanical waves. The rotation can be systematically tuned through helix geometry and propagation length and remains robust in aqueous environments. These findings establish a continuum composite platform for controlling mechanical wave polarization through structural chirality.

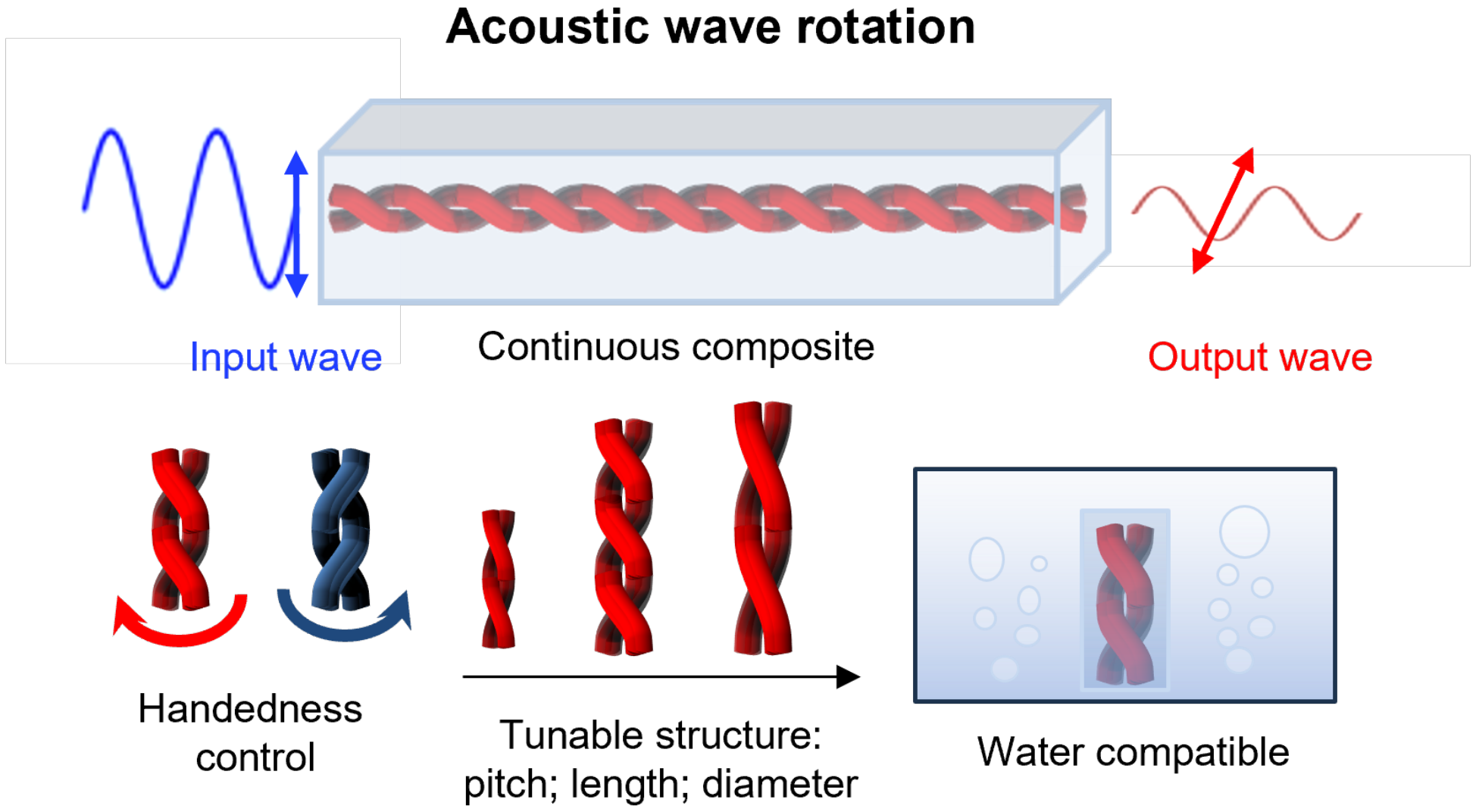

**Authors’ Contributions:**
Conceptualization: NAK
Methodology: WW
Investigation: WW, HJ, JL
Computational modeling: WC
Funding acquisition: XM, NAK
Supervision: XM, NAK
Writing – original draft: WW, WC, NAK.
Writing – review & editing: WW, WC, HJ, JL, AAP, FL, EMA, XM, NAK

# Supporting Information for

# Continuous Cosserat Composites with Helical Fibers Rotate Acoustic Waves

Wenbing Wu*[†], Wenting Cheng[†], Hongju Jung, Jun Lu, Andrea A. Poli, Fan Liu, Ellen M. Arruda, Xiaoming Mao*, Nicholas A. Kotov*

Corresponding authors:
wenbingw@umich.edu, maox@umich.edu, kotov@umich.edu

| Parameter | PDMS matrix | CNT yarn |
| --- | --- | --- |
| Density, $\rho$ (kg $m^{-3}$) | 1030 | 1300 |
| Young's modulus, $E$ | 2.4 MPa | 10 GPa |
| Poisson's ratio, $\nu$ | 0.499 | 0.3 |
| Isotropic loss factor, $\eta$ | 0.05 | 0.02 |

**Table S1.** Material parameters used in the finite-element simulations. PDMS values correspond to Sylgard 184 mixed at a 10:1 base-to-curing-agent ratio and cured at 70 °C, consistent with the fabrication protocol described in Methods. The modulus was selected within the reported range for this formulation so as to reproduce the measured transverse wave speed. The CNT yarn is modeled as an effective continuum; because *E*_yarn/*E*_PDMS $\approx 4 \times 10^3$.

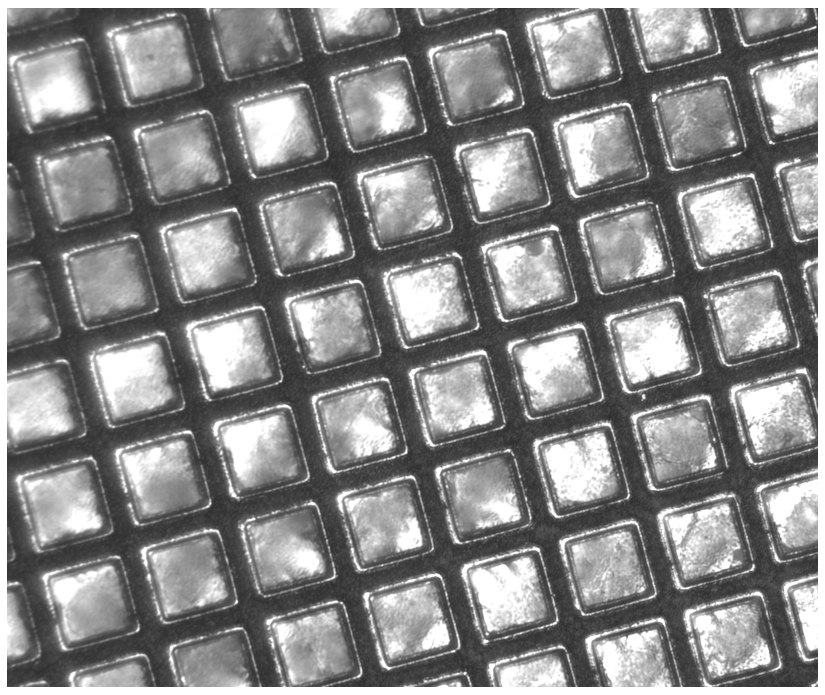

**Figure S1**. Calibration of the imaging system. A transmission electron microscopy (TEM) grid was imaged using the camera equipped with a 20× optical objective. The camera resolution is 2448 × 2048 pixels. Based on the known grid width of 63 μm, the spatial resolution was calculated to be ~204 nm per pixel.

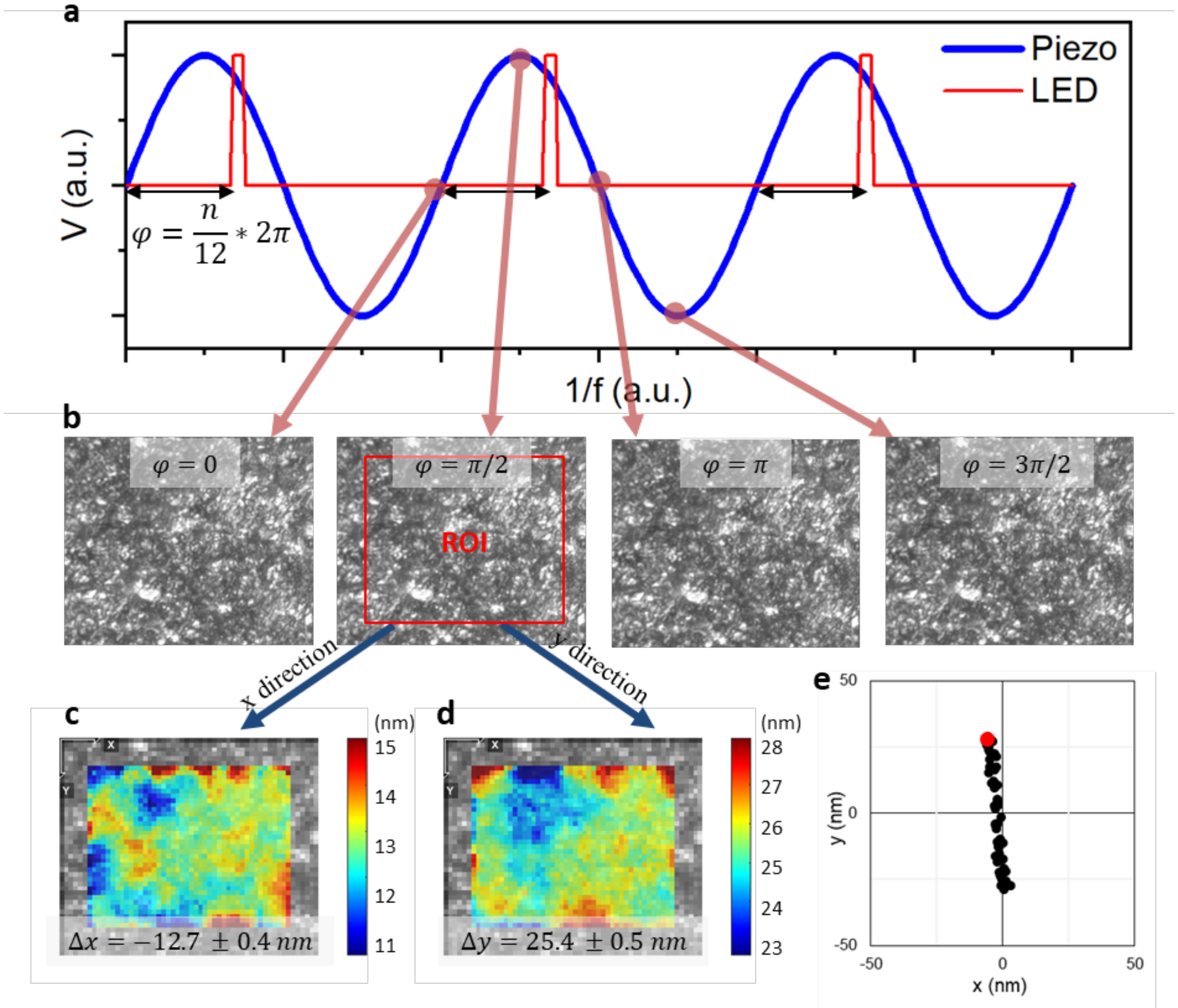

**Figure S2.** Example of the characterization process for mechanical wave polarization. (a) Schematic of phase-controlled stroboscopic imaging, where the excitation signal (piezo) and pulsed LED illumination are synchronized with a phase delay $\varphi = n/12 \cdot 2\pi$. (b) Representative surface images acquired at different phase delays within one oscillation cycle, with the region of interest (ROI) indicated. The full image size is 612 × 512 pixels, and the ROI used for analysis is 484 × 384 pixels. (c,d) Displacement fields in the x and y directions extracted using digital image correlation (DIC) for the image acquired at $\varphi = \pi/2$, showing nanometer-scale motion. (e) Reconstructed displacement trajectory obtained by plotting y versus x, from which the polarization direction is determined. The red dot corresponds to the displacement values shown in (c) and (d).

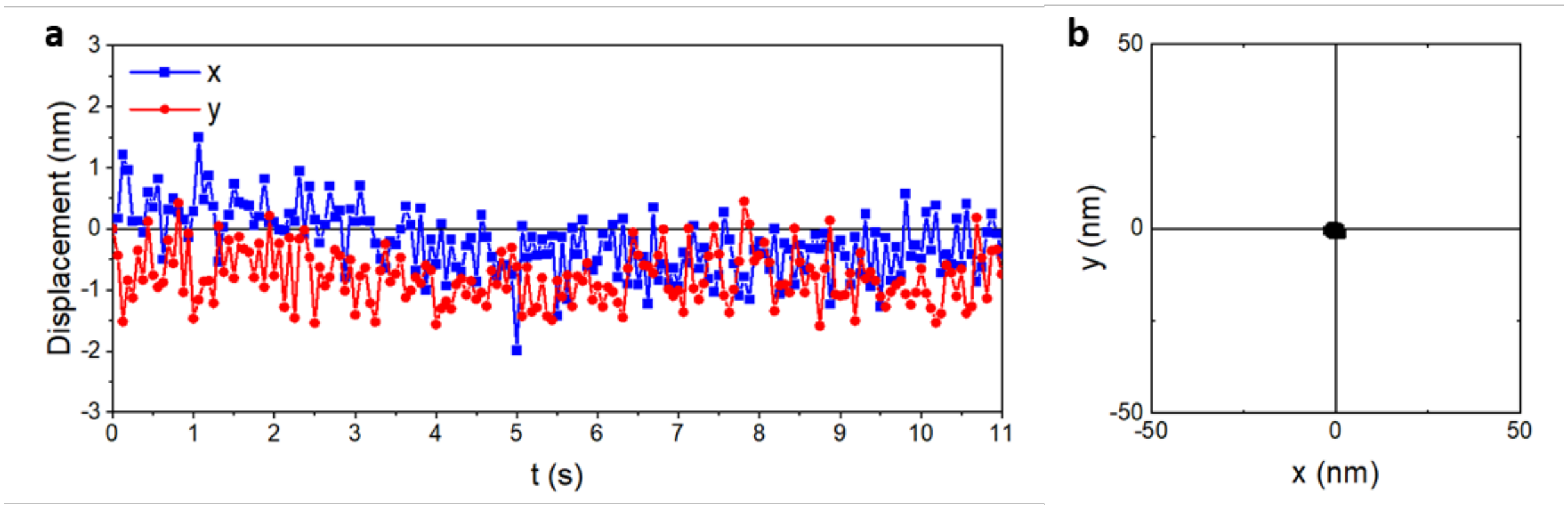

**Figure S3.** Measurement of the noise level of the displacement detection. (a) Displacement signals in the x and y directions recorded under zero excitation (piezo driving voltage V = 0), where the sample is ideally stationary. The measured fluctuations represent the intrinsic noise of the measurement system. (b) Corresponding displacement trajectory plotted as y versus x, showing that the data are confined near the origin. The noise level is estimated to be ~2 nm based on the spread of the displacement data.

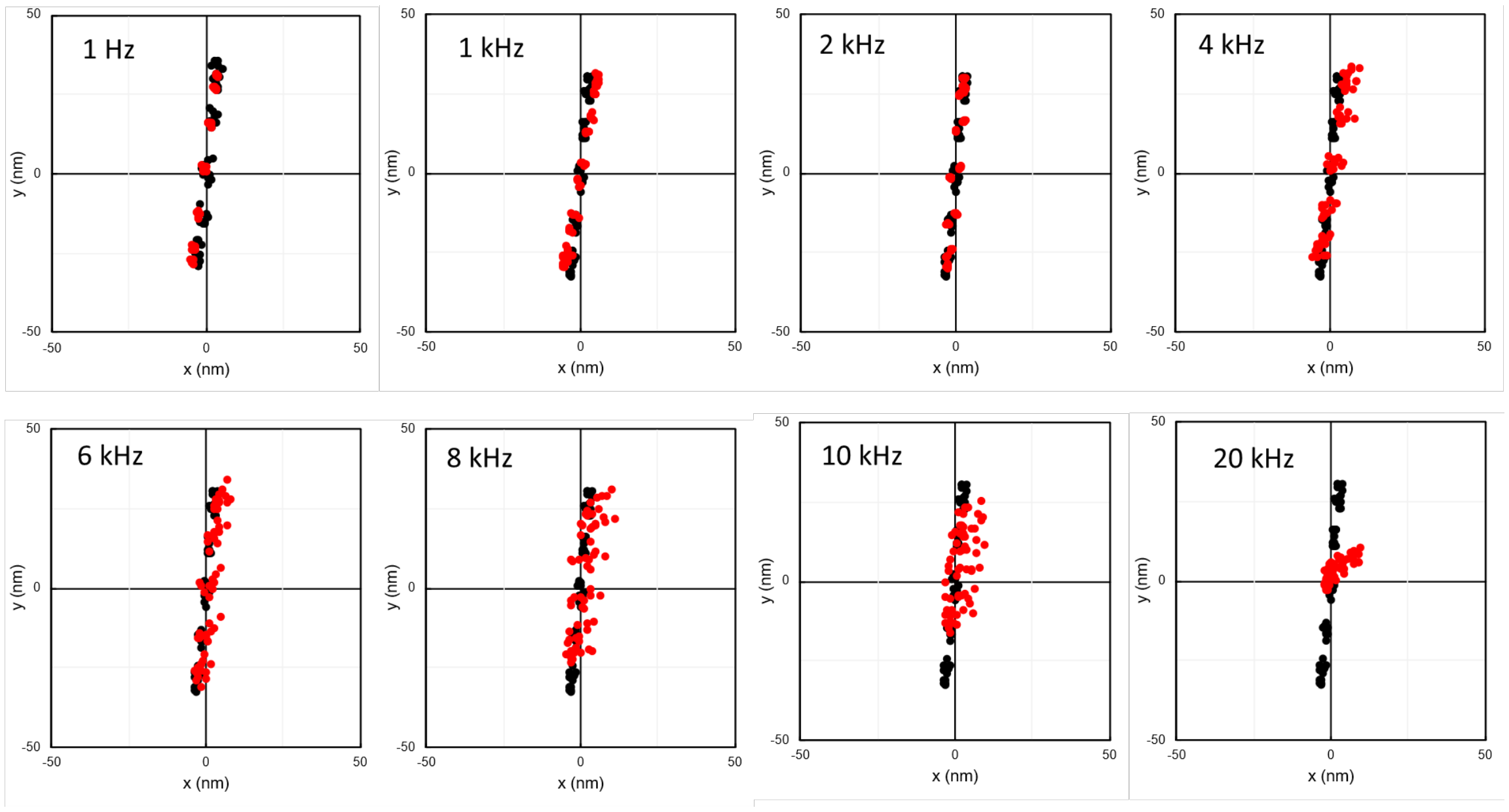

**Figure S4**. Control experiments on an achiral sample (PDMS pillar without the inclusion of twisted CNT yarn). Displacement trajectories (y versus x) measured at different excitation frequencies (1 Hz to 20 kHz) for a PDMS sample without embedded CNT yarns. The input (black) and output (red) polarization states remain aligned across all frequencies, indicating the absence of measurable polarization rotation. The sample become instable at 20 kHz excitation.

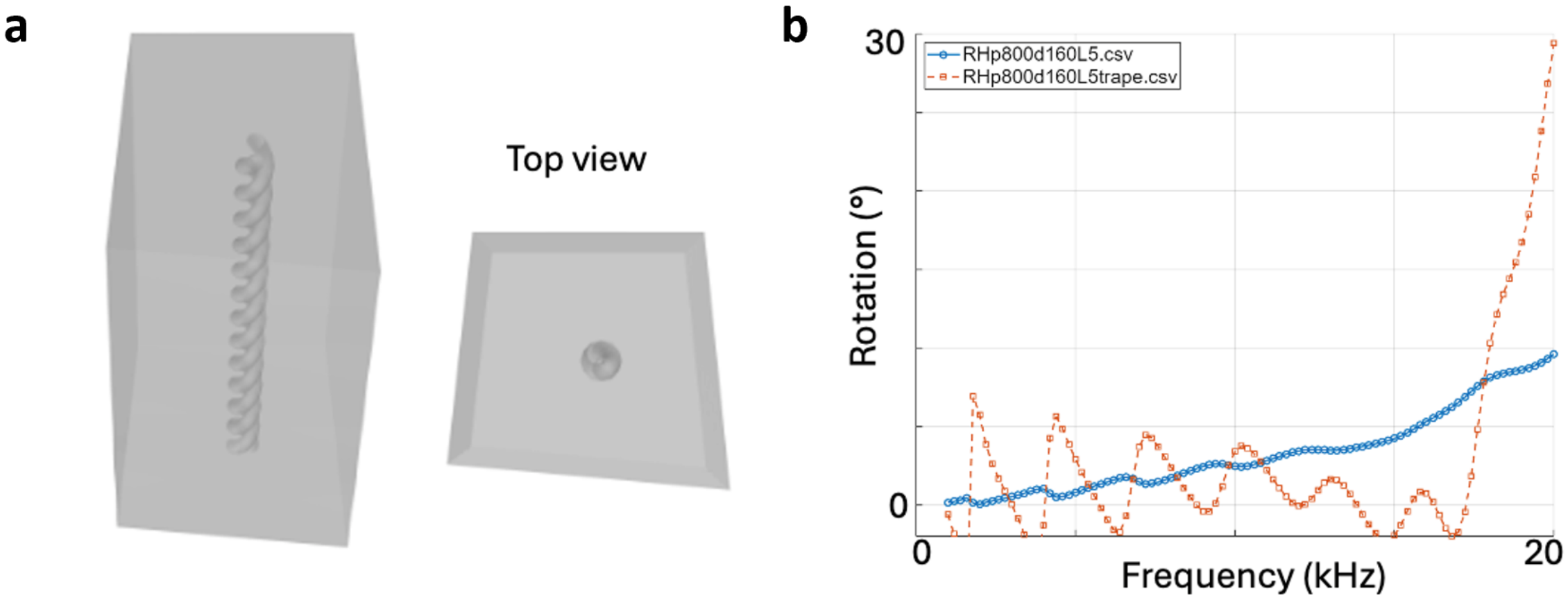

**Figure S5**. (a) The geometry of the trapezoidal chiral mechanical composite. The top view image shows the cross-section. (b) Simulated rotation angle versus frequency for the rectangular (blue) and trapezoidal (orange) cross-sections (p = 800 μm, d = 160 μm, L = 5 mm, right-handed).

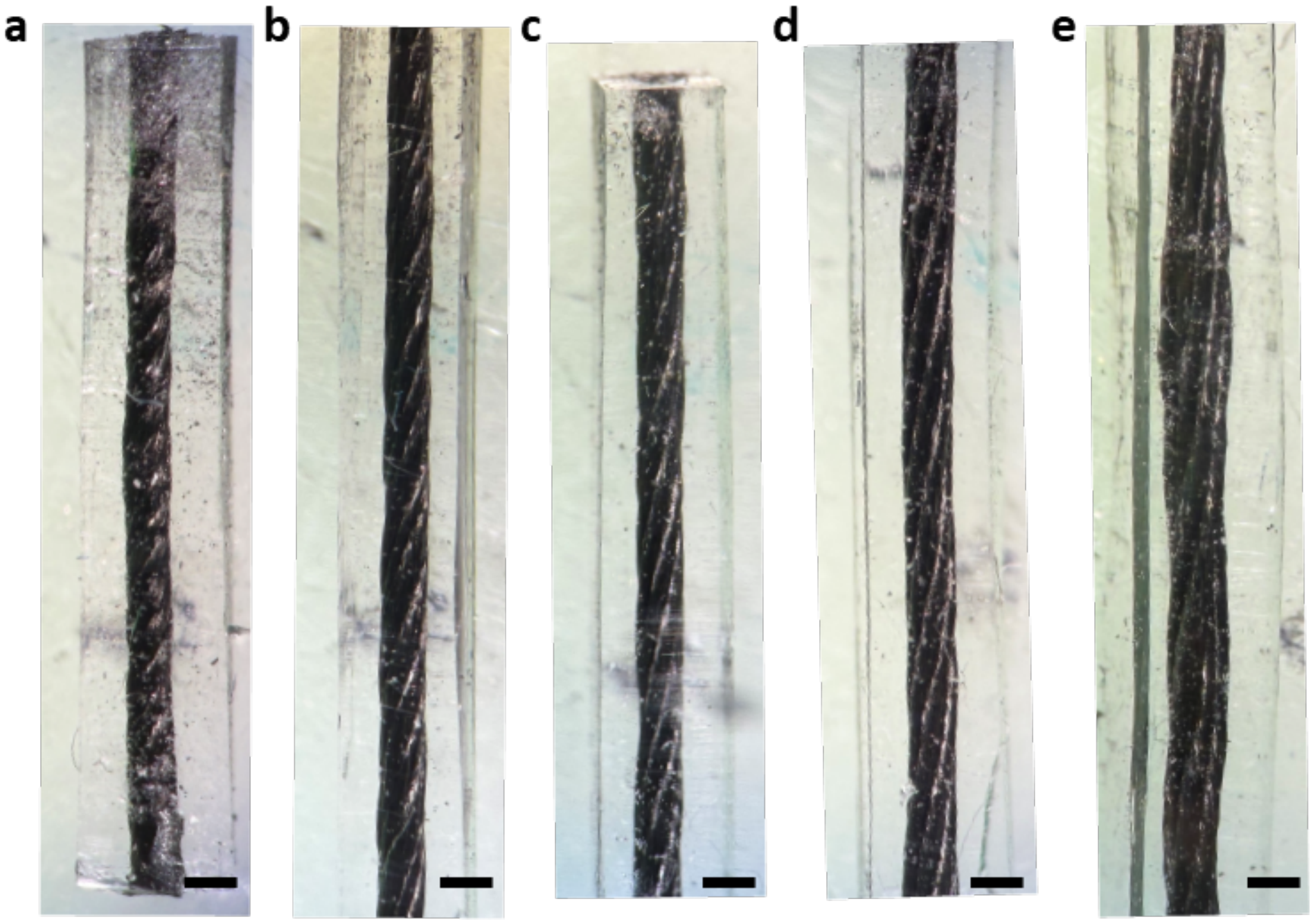

**Figure S6**. Photographs of samples with different pitch lengths: (a) 1.4 mm, (b) 2.3 mm, (c) 3.1 mm, (d) 4.2 mm, and (e) 6.4 mm. All samples are right-handed, with a CNT yarn diameter of 500 μm. Scale bar is 500 μm. All samples are 10 mm tall with a 1 mm × 1 mm cross-section.

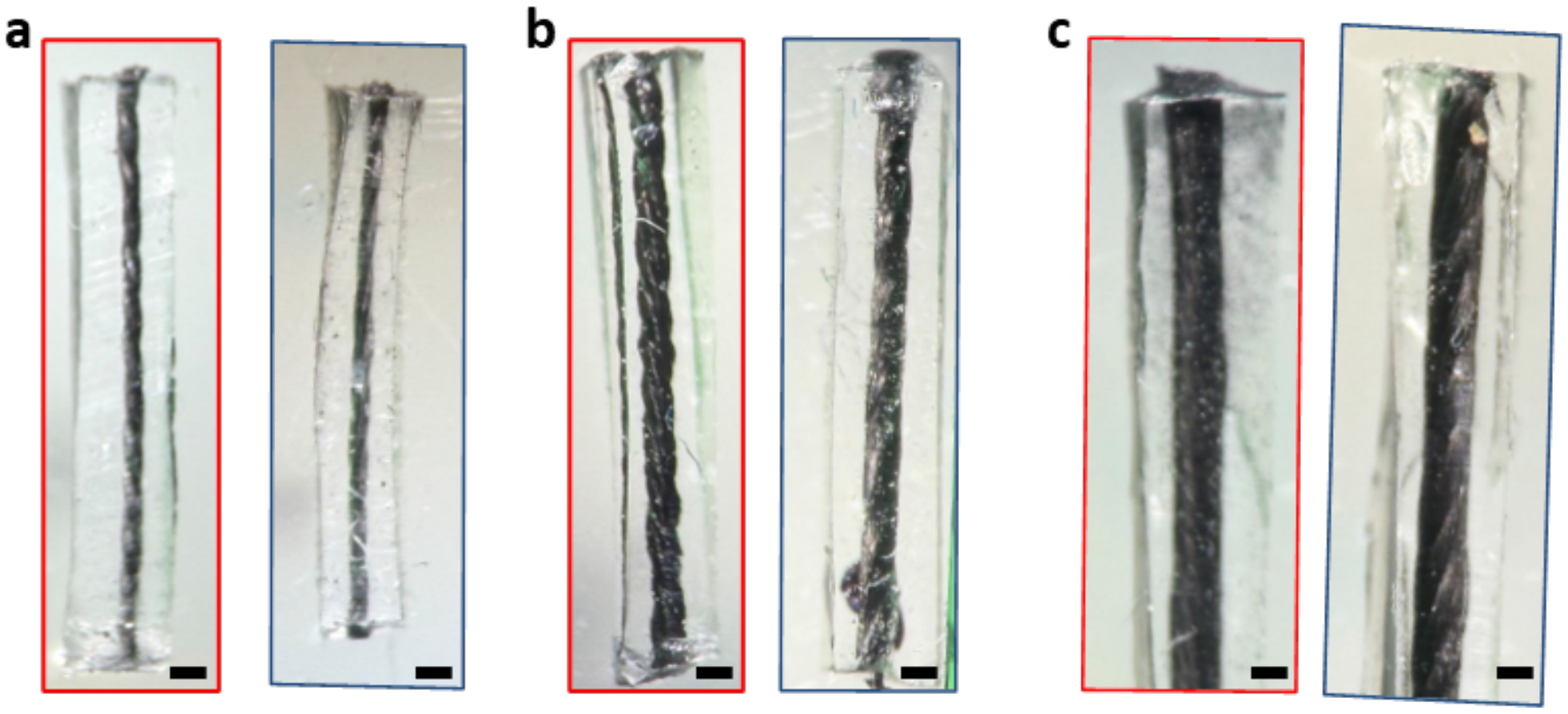

**Figure S7**. Photographs of samples with different CNT yarn diameters: (a) 150 μm, (b) 300 μm, and (c) 500 μm, each shown for both left- (red) and right-handed (blue) twists. Scale bar is 300 μm. All samples are 5 mm tall with a 1 mm × 1 mm cross-section.

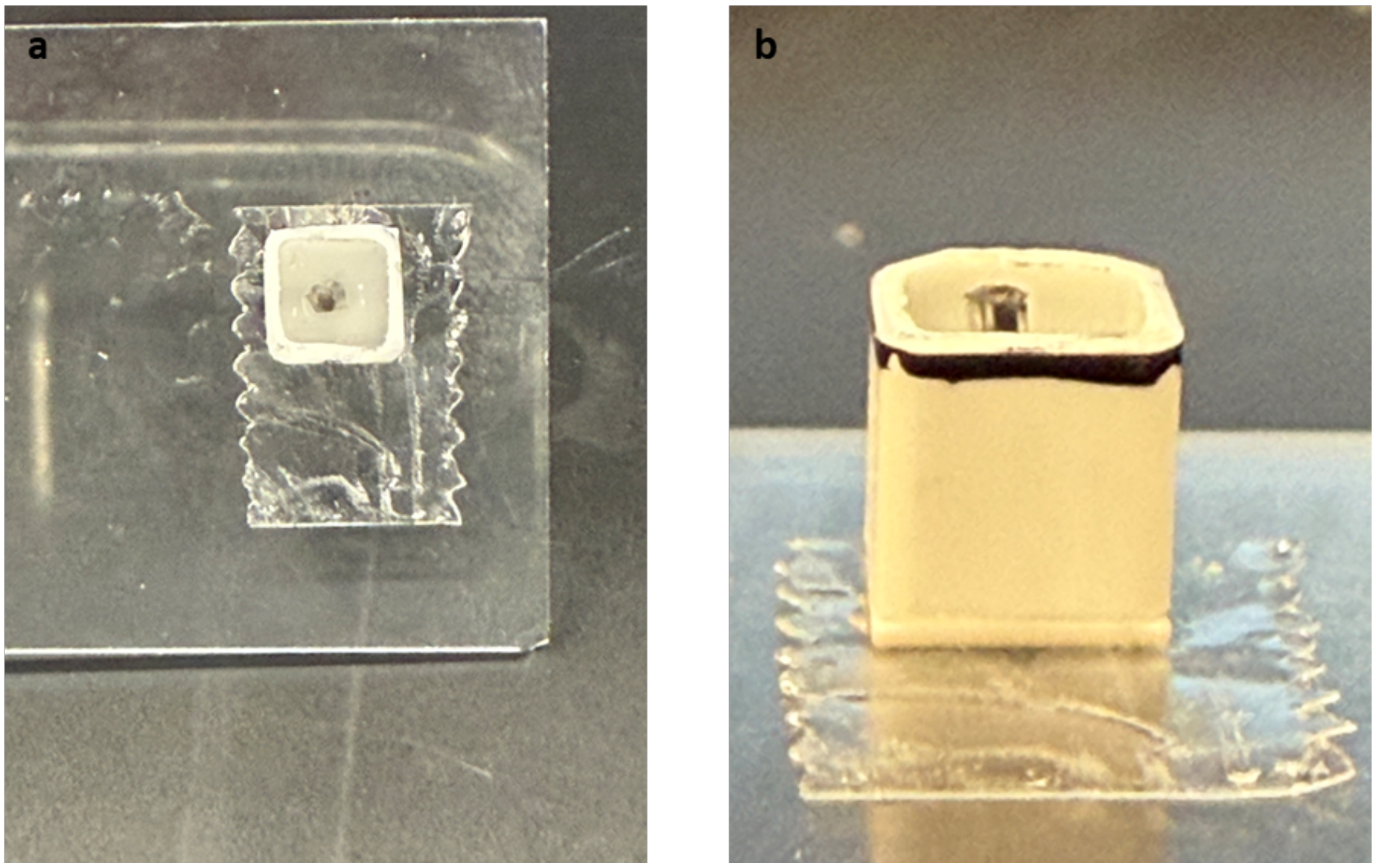

**Figure S8**. Top-view (a) and side-view (b) photographs of the sample measured in a water environment.